\documentclass[letterpaper,10pt,conference]{IEEEtran}

\usepackage{amsmath,amssymb,amsthm,graphicx}
\usepackage[noadjust]{cite}
\usepackage{flushend}
\usepackage{arydshln}
\newtheorem{assumption}{Assumption}
\newtheorem{theorem}{Theorem}

\IEEEoverridecommandlockouts

\begin{document}
\title{Formation Control Around a Source for Double-Integrator Agents}
\author{
	\IEEEauthorblockN{
		Farzaneh Karimi\IEEEauthorrefmark{1},
		Mohammad Abdollahi\IEEEauthorrefmark{1},
		Mohsen Mojiri\IEEEauthorrefmark{1}, and
		Mohammadali Ghadiri-Modarres\IEEEauthorrefmark{2}
	}
	\IEEEauthorblockA{
		\IEEEauthorrefmark{1} Department of Electrical and Computer Engineering,
		Isfahan University of Technology, Isfahan, 84156-83111, Iran\\
		\IEEEauthorrefmark{2} Department of Electrical Engineering,
		Arak University of Technology, Arak, 38181-41167, Iran
	}
}
\IEEEaftertitletext{
	\begin{abstract}
		This paper develops a biased extremum-seeking controller for
		deploying planar double-integrator agents around a source
		whose location is unknown. Each agent uses a local measurement
		of the signal source and a bias vector that specifies its desired
		distance from the source. A Hessian estimate converts this
		displacement into a correction to the gradient feedback, which
		is then passed through compensators designed
		for stabilizing the double-integrator dynamics. For a quadratic map, periodic
		averaging yields sufficient conditions on the compensator
		parameters for a locally exponentially stable periodic response
		near each assigned position at sufficiently high excitation
		frequencies. Simulations show that suitable choices of the bias
		vectors yield circular, logarithmic spiral, and line formations.
	\end{abstract}


	\medskip
	\hrule height 0.4pt\relax
	\smallskip
}
\maketitle
\raggedbottom

\section{Introduction}
\label{sec:intro}
Extremum seeking (ES) is a feedback method for optimizing an
unknown static map in real time using measurements of its output.
In perturbation-based ES, small periodic signals, called dithers,
probe the map near the current operating point. Demodulating the
measured response yields local derivative information.
Gradient-based ES uses an estimate of the gradient to direct the
search, while Newton-based ES also uses curvature information
to adjust the update law~\cite{ghaffari_multivariable_2012}.
Averaging connects the effect of the periodic excitation to the
local stability of the feedback loop~\cite{krstic_stability_2000}.

One application of ES is source localization when position
measurements are unavailable. The position of a mobile agent
is the input to the map, and the signal strength measured at
that position is its output. If the signal is strongest at
the source, locating the source amounts to finding the
maximizer of the map. For nonholonomic unicycles, source-seeking
schemes have been developed by tuning the forward
velocity~\cite{zhang2007forward} or the angular
velocity~\cite{cochran2009angular}. Other designs regulate
both velocities so that the vehicle can slow down near the
source~\cite{ghods2010speed,lin2017stochastic}. The trigonometric
structure of the unicycle kinematics can also provide the probing
motion used for demodulation~\cite{ghadiri2017gps}.

The choice of agent model determines how the controller changes
the position at which the signal is measured. A single-integrator
model takes velocity as its input, so the controller directly
specifies the rate of change of position. A double-integrator
model takes acceleration as its input and retains velocity as a
state. This model is useful for force-actuated platforms because
it captures the effect of translational inertia during acceleration
and braking. The additional integrator introduces phase lag into
the ES loop. Zhang, Siranosian, and Krsti\'c~\cite{zhang2007extremum}
addressed this issue for a force-actuated planar point mass using
a phase compensator along each coordinate.

For a group of agents, the unknown source can also serve as the
reference for a prescribed formation. In this setting, the desired
position of each agent is specified by its distane from the
source. The collection of these distane determines the
geometry even when the absolute target positions are unknown.
Related work has used relative sensing to achieve a higher
deployment density near a source~\cite{ghods2012deployment} and
angular-velocity control to organize nonholonomic agents into
a circular formation around it~\cite{ghane2025circular}.

Biased ES enables the realization of desired spatial displacements through local feedback. In~\cite{ghadiri2021biased}, this approach is employed to coordinate a group of velocity-actuated and holonomic agents in locating the maximum of a static map while simultaneously forming a prescribed geometric pattern around it. Each agent adjusts its position based on its local map measurement and an assigned bias vector, whose direction and magnitude collectively define the desired formation.

This paper combines the bias correction
of~\cite{ghadiri2021biased} with the phase-compensated acceleration
feedback of~\cite{zhang2007extremum} for fully actuated planar
double-integrator agents. The main contributions are as follows.
\begin{enumerate}
	\item We develop a biased ES controller that uses a local
	measurement of the map output and a constant bias vector
	for each agent. The controller places the Hessian-weighted
	bias correction at the input to the phase compensators.
	In the average model, the assigned biases determine the
	equilibrium positions and thereby specify the formation
	around the unknown source.

	\item We derive sufficient local stability conditions for
	the compensator design. For a diagonal Hessian, the poles
	and zeros can be chosen independently along the two axes.
	While for a non-diagonal Hessian, an identical compensator can be selected in both directions.
\end{enumerate}

Section II formulates the problem, and Section III presents the
control law. Section IV analyzes local stability. Section V presents
the simulation results, and Section VI concludes the paper.

\begin{figure}[!t]
    \centering
    \includegraphics[width=\columnwidth]{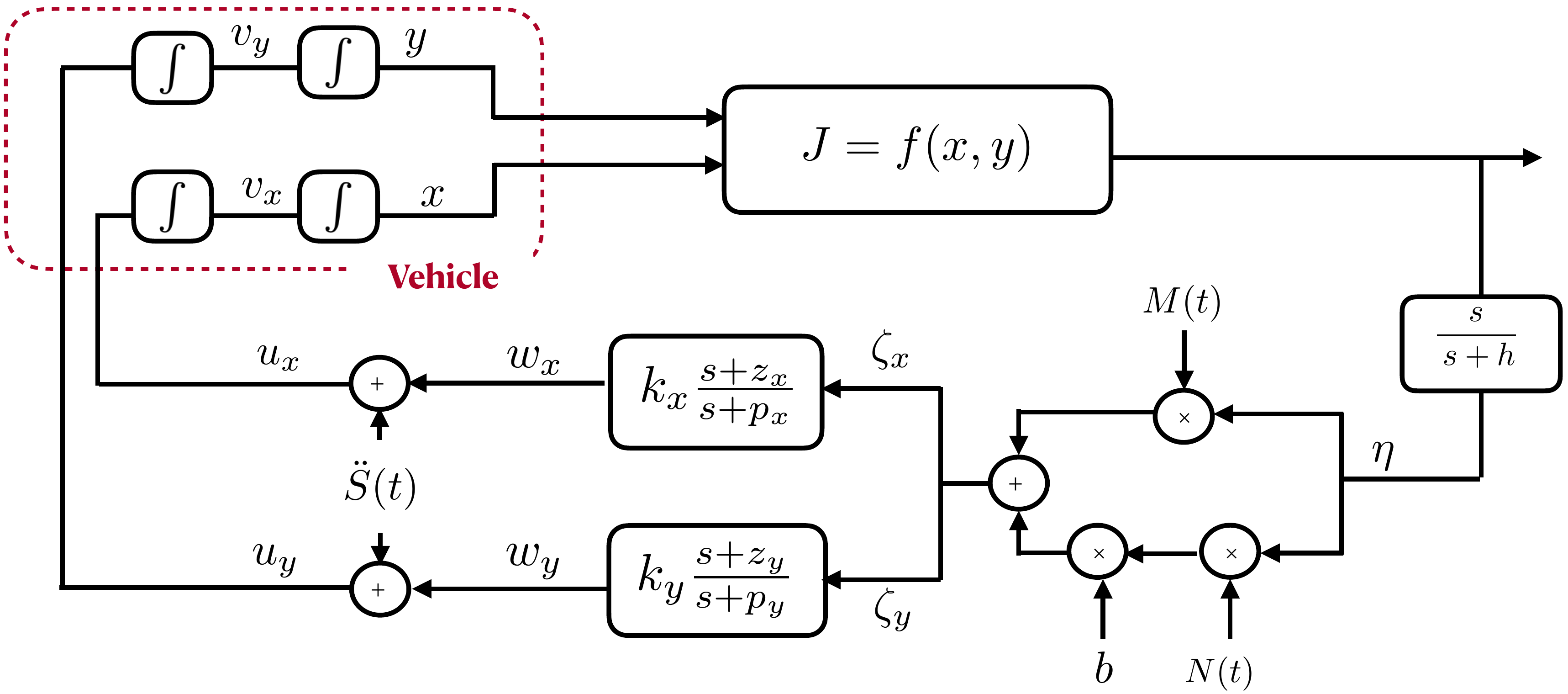}
    \caption{Biased source seeking for a planar force-actuated
    agent.}
    \label{fig:block_diagram}
\end{figure}
	\section{Problem Formulation}
Consider an agent modeled as a forced-actuated point
mass in plane $\ddot{\theta}(t)=u$,
where $\theta(t)=(x, y)$ is the vector of position of vehicle,
and $u=(u_x, u_y)$ is  the vector of vehicle’s acceleration. The vehicle navigates in the plane and is controlled by its accelerations. Assume that the space hosts a signal source that emits some sort of a measurable signal field. The distribution
of the signal field is unknown, however, it is assumed that
the signal strength is maximum at the source location and is
decreasing away from it. The vehicle is able to measure the
signal field strength by its sensor.

In the source seeking problem, the agent moves under the influence of an unknown scalar field $J(t)=f(x,y)$ that has a unique local maximum at $\theta^*=(x^*, y^*)$.
The goal is to design a control law that uses only the measured output $J(t)$ to stabilize the agent at a point that is offset by a known constant bias vector $b=[b_x, b_y]^T$ from the source, i.e.,
\begin{align}
	\lim_{t\to\infty} \big(\theta(t) - \theta^*\big) = b
\end{align}
For clarity of our presentation we assume that the nonlinear map is quadratic around the unknown peak $(x^*, y^*)$
\begin{equation}\label{eq:quadratic_field}
	J = f^* - \frac{1}{2} \begin{bmatrix} x-x^* & y-y^* \end{bmatrix} H \begin{bmatrix} x-x^* \\ y-y^*\end{bmatrix},
\end{equation}
where $f^*=f(x^*,y^*)$ and  its Hessian $H=\nabla^2 f(x^*,y^*)=\begin{bmatrix}
	f_{xx} & f_{xy} \\
	f_{xy}& f_{yy}
\end{bmatrix}$ being positive definite.
\section{Control Law Design}
In \cite{zhang2007extremum}, an ES scheme was
developed that steers a force-actuated
planar point mass toward the maximizer of an unknown map. The
controller uses the scalar signal measured at the agent's current
position, without position or velocity measurements. Periodic
acceleration inputs perturb the agent's trajectory, and the
resulting variations in the measured signal provide information
about the direction of ascent.
In this section we modify the proposed scheme in \cite{zhang2007extremum} to steer the double-integrator agent to distance (bias) from the source of signal. In this manner, it is possible to have various and arbitrary formation around a source.

As in the single-integrator biased ES scheme~\cite{ghadiri2021biased},
the bias vector \(b\) specifies the desired displacement from the
maximizer. For the quadratic map in~\eqref{eq:quadratic_field},
adding \(b\) directly to the gradient would give a displacement
of \(H^{-1}b\), which depends on the unknown Hessian of the map.
We therefore estimate the Hessian to construct the gradient
correction \(Hb\).

Fig. \ref{fig:block_diagram} shows the proposed scheme for biased source seeking by a force-actuated point mass (double integrator). The demodulation signals are chosen as
\begin{equation}
	M(t)=\begin{bmatrix}\frac{2}{a_x}\sin(\omega_x t) \\ \frac{2}{a_y}\sin(\omega_y t)\end{bmatrix},\quad
	\ddot S(t)=\begin{bmatrix}-a_x\omega_x^2\sin(\omega_x t) \\ -a_y\omega_y^2\sin(\omega_y t)\end{bmatrix},
\end{equation}
and the demodulation signal for Hessian estimation is
\begin{equation}
	N(t)=\begin{bmatrix}
		\frac{16}{a_x^2}\!\left(\sin^2(\omega_x t)-\frac{1}{2}\right) & \frac{4}{a_xa_y}\sin(\omega_x t)\sin(\omega_y t) \\
		\frac{4}{a_x a_y}\sin(\omega_x t)\sin(\omega_y t) & \frac{16}{a_y^2}\!\left(\sin^2(\omega_y t)-\frac{1}{2}\right)
	\end{bmatrix}
\end{equation}
To stabilize the vehicle dynamics, which exhibit a double-integrator behavior $1/s^2$ in the vehicle model, a stabilizing compensator  of the form $k_i\frac{s+z_i}{s+p_i}$ ($i=x,y$), is used in each direction for  the input signal $\zeta(t)=[\zeta_x(t),\zeta_y(t)]^T
=M(t)\eta(t)-N(t)\eta(t)b$. Whose role is to recover some of the phase lost in the feedback loop due to the addition of the second integrator. The corresponding outputs are
\begin{subequations}
	\begin{align}
		&w_{x}=k_x\frac{s+z_x}{s+p_x}\zeta_x=k_x\zeta_x +k_x\frac{z_x-p_x}{s+p_x}\zeta_x \\
		&w_{y}=k_y\frac{s+z_y}{s+p_y}\zeta_y=k_y\zeta_y +k_y\frac{z_y-p_y}{s+p_y}\zeta_y
	\end{align}
\end{subequations}
consider state vector of the compensator $c=[c_x, c_y]$, where $c_x=\frac{z_x-p_x}{s+p_x}\zeta_x$ and $c_y=\frac{z_y-p_y}{s+p_y}\zeta_y $. The compensator dynamics are given by:
\begin{subequations}
	\begin{align}
		&	\quad \dot c_x = -p_x c_x + (z_x-p_x)\zeta_x \\
		&	\quad \dot c_y = -p_y c_y+ (z_y-p_y)\zeta_y
	\end{align}
\end{subequations}
The acceleration along each axis is the sum of the corresponding
compensator output and the acceleration dither. The agent's
velocity dynamics are therefore given by
\begin{subequations}
	\begin{align}
		\dot{v}_x &= w_x - a_x\omega_x^2\sin(\omega_x t),\\
		\dot{v}_y &= w_y - a_y\omega_y^2\sin(\omega_y t).
	\end{align}
\end{subequations}
Also, the filtered signal $\eta$ is output of the high-pass filter $\frac{s}{s+h}$ that removes the DC component of $J$.  Let
\begin{equation}
	e = \frac{h}{s + h}[J] - f^{*},
	\label{equation e}
\end{equation}
then $\eta:=({s}/{(s + h)})[J] = J - ({h}/{(s + h)})[J] = J - f^{*} - e.$ Therefore,  $\dot{e}=h\eta$.  In summary, the overall system dynamics is given by
\begin{subequations}
	\begin{align}
		&\frac{d}{dt}\begin{bmatrix}
			{{x}}\\
			{{y}}
		\end{bmatrix}=
		\begin{bmatrix}
			v_x\\
			v_y
		\end{bmatrix}\\
		&	\frac{d}{dt}	\begin{bmatrix}
			{{v}}_x\\
			{v}_y
		\end{bmatrix}=K
		\begin{bmatrix}
			c_x\\
			c_y
		\end{bmatrix}+ K
			\zeta
	-\begin{bmatrix}a_x\omega_x^2\sin(\omega_x t) \\ a_y\omega_y^2\sin(\omega_y t)\end{bmatrix}
		\\
		&\frac{d}{dt}	\begin{bmatrix}
			c_x \\
			c_y
		\end{bmatrix}=-
		P
		\begin{bmatrix}
			c_x\\
			c_y
		\end{bmatrix}+
        (Z-P)\zeta\\
		&\frac{de}{dt}=h \eta
	\end{align}
	\label{eq:SYS_overall}
\end{subequations}
Where in $K=\mathrm{diag}(k_x,k_y)$, $P=\mathrm{diag}(p_x,p_y)$, $Z=\mathrm{diag}(z_x,z_y)$.
\section{Stability Analysis}
To analyze the stability of the system, let us
introduce the error variables
\begin{equation}
	\begin{aligned}
		\tilde x&= x - x^* - a_x\sin(\omega_x t) - b_x, \\
		\tilde y&= y- y^* - a_y\sin(\omega_y t) - b_y, \\
		\tilde v_x &= v_x - a_x\omega_x\cos(\omega_x t), \\
		\tilde v_y &= v_y - a_y\omega_y\cos(\omega_y t)
	\end{aligned}
	\label{newCor}
\end{equation}
Consider $\frac{1}{\omega} = \mathrm{LCM}\{\frac{1}{\omega_{x}}, \frac{1}{\omega_{y}}\}$ and define
$
\bar{\omega}_i = \frac{\omega_i}{\omega}, \quad i = x, y$.
In the new time scale $\tau = \omega t$, we have
\begin{subequations}
	\begin{align}
		&\frac{d}{d\tau}\begin{bmatrix}
			{\tilde{x}}\\
			{\tilde{y}}
		\end{bmatrix}=\frac{1}{\omega}
		\begin{bmatrix}
			\tilde v_x\\
			\tilde v_y
		\end{bmatrix}\\
		&	\frac{d}{d\tau}	\begin{bmatrix}
			{\tilde{v}}_x\\
			{\tilde{v}}_y
		\end{bmatrix}=\frac{1}{\omega} K
		\begin{bmatrix}
			c_x\\
			c_y
		\end{bmatrix}+\frac{1}{\omega} K \zeta (\tau/\omega)
		\\
		&\frac{d}{d\tau}	\begin{bmatrix}
			c_x \\
			c_y
		\end{bmatrix}=-\frac{1}{\omega}
		P
		\begin{bmatrix}
			c_x\\
			c_y
		\end{bmatrix}+\frac{1}{\omega}
		(Z-P)\zeta  (\tau/\omega)\\
		&\frac{de}{d\tau}=\frac{1}{\omega}h \eta
	\end{align}
	\label{avgSYS}
\end{subequations}
where, in the transformed coordinates \eqref{newCor},
\begin{equation}
	\eta = -\tfrac{1}{2} \!\!\begin{bmatrix}
		\tilde x+b_x\!+\!a_x\sin(\bar{\omega}_x \tau) \\
		\tilde y+b_y\!+\!a_y\sin(\bar{\omega}_y\tau)
	\end{bmatrix}^{\!T}\!H\!\begin{bmatrix}
		\tilde x+b_x\!+\!a_x\sin(\bar{\omega}_x \tau) \\
		\tilde y+b_y\!+\!a_y\sin(\bar{\omega}_y\tau)
	\end{bmatrix} - e
	\label{newEta}
\end{equation}
For sufficiently large $\omega$, system~\eqref{avgSYS} takes the
standard form of the averaging theorem with $\epsilon=1/\omega$
as the small parameter and the averaging period is $T=2\pi$.
Over one period, the demodulated signals satisfy~\cite{ghaffari_multivariable_2012}
\begin{align}
    \frac{1}{T}\int_0^T M(\sigma/\omega)\eta(\sigma/\omega)\,d\sigma
        &= -H\begin{bmatrix}
            \tilde{x}_{av}+b_x\\
            \tilde{y}_{av}+b_y
        \end{bmatrix},\\
    \frac{1}{T}\int_0^T N(\sigma/\omega)\eta(\sigma/\omega)\,d\sigma
        &= -H.
\end{align}
Using these identities to average~\eqref{avgSYS} gives
\begin{subequations}
	\begin{align}
		&\frac{d}{d\tau}\begin{bmatrix}
			{\tilde{x}_{av}}\\
			{\tilde{y}_{av}}
		\end{bmatrix}=\epsilon
		\begin{bmatrix}
			\tilde v_{x,av}\\
			\tilde v_{y,av}
		\end{bmatrix}\\
		&	\frac{d}{d\tau}	\begin{bmatrix}
			{\tilde{v}}_{x, av}\\
			{\tilde{v}}_{y, av}
		\end{bmatrix}=\epsilon K
		\begin{bmatrix}
			c_{x,av}\\
			c_{y,av}
		\end{bmatrix}-\epsilon K	H\begin{bmatrix}
			\tilde{x}_{av} \\
			\tilde{y}_{av}
		\end{bmatrix} \\
		\nonumber	&\frac{d}{d\tau}	\begin{bmatrix}
			c_{x,av}\\
			c_{y,av}
		\end{bmatrix}=-\epsilon\!
		P
		\begin{bmatrix}
			c_{x,av}\\
			c_{y,av}
		\end{bmatrix}\!\!-\!\epsilon
		(Z-P)H\begin{bmatrix}
			\tilde{x}_{av} \\
			\tilde{y}_{av}
		\end{bmatrix} \\
		\nonumber&\frac{de_{av}}{d\tau}=- \frac{\epsilon h }{2}
		\begin{bmatrix}
			\tilde{x}_{av} + b_x \\
			\tilde{y}_{av} + b_y
		\end{bmatrix}^T
		H
		\begin{bmatrix}
			\tilde{x}_{av} + b_x \\
			\tilde{y}_{av} + b_y
		\end{bmatrix}-\epsilon h e_{av}\\
		&\hspace{4cm}	- \frac{\epsilon h }{4}(a_x^2f_{xx}+a_y^2f_{yy})
	\end{align}
	\label{avgSYS2}
\end{subequations}
and its equilibrium point is
\begin{equation}
	\begin{aligned}
		&{\tilde{x}}_{av}^{eq}={\tilde{y}}_{av}^{eq}=\tilde v_{x,av}^{eq}=\tilde v_{y,av}^{eq} ={c}_{y,av}^{eq}={c}_{y,av}^{eq}=0,\\
		&e_{av}^{eq}=-\tfrac{1}{2}f_{xx}\big(b_x^2 + \tfrac{a_x^2}{2}\big)
		- f_{xy}b_xb_y
		-\tfrac{1}{2} f_{yy}\big(b_y^2 + \tfrac{a_y^2}{2}\big)
		\label{eq: equil_point}
	\end{aligned}
\end{equation}
The Jacobian of the average system \eqref{avgSYS2} at the equilibrium points \eqref{eq: equil_point} is

\begin{equation}
	\mathcal{J}\big|_{\mathrm{eq}}
	=
	\left[
	\begin{array}{ccc:c}
		0 & I_2 & 0 & 0\\
		-KH & 0 & K & 0\\
		-(Z-P)H & 0 & -P & 0\\
		\hdashline
		-h(HV)^T & 0 & 0 & -h
	\end{array}
	\right].
\end{equation}
The characteristic polynomial of the Jacobian matrix can be factorized as
$
\det(sI_7-\mathcal{J})=(s+ h)\det(sI_6-\mathcal{J}_r).
$
Since \(h>0\), the stability analysis can be carried out by deriving the characteristic polynomial \(\Delta(s)\) through two successive applications of the Schur complement, as follows:
\begin{equation}
	\begin{aligned}
		\Delta(s)&=\det\!\big(s^2(sI_2+P)\!+\!K(sI_2+Z)H\big)\\
		&=\!\big(s^3 + p_x s^2 \!+\!k_x(s\!+\!z_x)f_{xx}\big)\!\!\big(s^3\!+\! p_y s^2\!\!+\!k_y(s\!+\!z_y)\!f_{yy}\big)\\
		&\hspace{0.5cm}+ k_xk_y f_{xy}^2 (s+z_x)(s+z_y)
	\end{aligned}
\end{equation}
In the case of the diagonal Hessian matrix that is $f_{xy} = 0$
the characteristics polynomial is
\begin{align}
	\nonumber	\Delta(s) = (s^3 &+ p_x s^2 + k_x f_{xx} s +k_x z_x f_{xx})\\
	&\times	(s^3
	+ p_y s^2 +k_y f_{yy} s+ k_y z_y f_{yy})
\end{align}
In this case, $\Delta(s)$ is Hurwitz if $p_x >z_x$ and $p_y > z_y$.

In general case of non-diagonal Hessian the investigation of
Hurwitz stability of $\Delta (s)$ is difficult even more
impossible. In this case, for simplicity we assume that
$z_x =z_y =z$ and $p_x = p_y =p$ that is identical compensator in
two paths. Therefore
\begin{align}
	\Delta(s) = (s^3 + p s^2 + \alpha_+ s + \alpha_+ z)(s^3 + p s^2 + \alpha_- s + \alpha_- z)
\end{align}

$\alpha_\pm$ are the roots of $s^2 -tr(KH) s + det(KH) = 0$, which are the eigenvalues of the matrix $KH$.
For stability of $\Delta(s)$ it is needed $p >z$ and $\alpha_\pm >0$. Note that $KH$ is positive definite matrix and its eigenvalues $\alpha_\pm$ are positive. Thus choosing $p>z>0$ ensures that $	\mathcal{J}$ is Hurwitz and the average system is locally exponentially stable. We collect the sufficient conditions for local exponential stability of the average equilibrium in the following assumption.
\begin{assumption}
	\label{ass:compensators}
	The gains satisfy \(k_x,k_y>0\) and \(h>0\). For a diagonal
	Hessian, choose \(p_x>z_x>0\) and \(p_y>z_y>0\),
	with independent choices on the two axes. For a non-diagonal
	Hessian, use \(p_x=p_y=p\) and \(z_x=z_y=z\),
	with \(p>z>0\).
\end{assumption}
Under Assumption~\ref{ass:compensators}, the averaging
theorem~\cite{Khalil:1173048} yields the following local stability
result for the original closed-loop system.
\begin{theorem}
Consider the closed loop in \eqref{eq:SYS_overall}
under
Assumption~\ref{ass:compensators}. For sufficiently large \(\omega\), the closed loop has a locally
unique, exponentially stable periodic solution of period \(T/\omega\).
For trajectories starting sufficiently close to this solution,
\begin{equation}
    \limsup_{t\to\infty}\|\theta(t)-\theta^*-b\|
    =O\!\left(\sqrt{a_x^2+a_y^2}+\frac{1}{\omega}\right).
    \label{eq:practical-bound}
\end{equation}
\end{theorem}
\begin{proof}
The transformed system \eqref{avgSYS} is periodic in \(\tau\)
and has \(\epsilon=1/\omega\) as its small parameter.
Under Assumption~\ref{ass:compensators}, the Hurwitz Jacobian
makes the equilibrium of \eqref{avgSYS2} locally exponentially
stable. The periodic averaging result in~\cite{Khalil:1173048}
therefore gives a locally unique stable \(T\)-periodic solution
in the transformed coordinates for sufficiently small
\(\epsilon>0\). Its transformed position error is
\(O(1/\omega)\) for fixed dither amplitudes. The periodic change
of coordinates \eqref{newCor} preserves the period in fast time
and restores the position dither \(S(t)\), whose norm is bounded
by \(\sqrt{a_x^2+a_y^2}\). Returning to physical time gives
period \(T/\omega\) and the bound in \eqref{eq:practical-bound}.
\end{proof}

\begin{figure}[!t]
    \centering
    \includegraphics[width=0.94\linewidth]{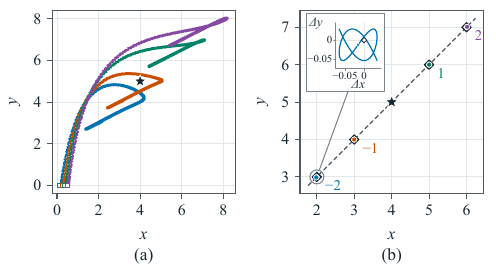}
    \caption{Four-agent line formation. (a) Trajectories, the star marks the source.
    (b) Final formation.}
    \label{fig:formation-line}

    \vspace{\floatsep}
    \includegraphics[width=0.94\linewidth]{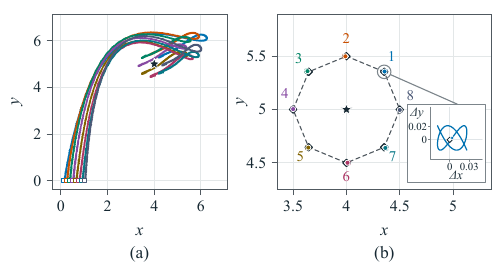}
    \caption{Eight-agent circular formation. (a) Vehicle trajectories, the star marks the source. (b) Final formation.}
    \label{fig:formation-circle}

    \vspace{\floatsep}
    \includegraphics[width=0.94\linewidth]{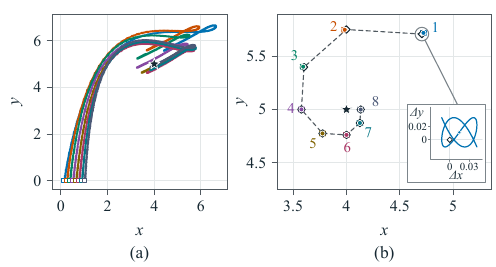}
    \caption{Eight-agent logarithmic spiral formation. (a) Vehicle trajectories, the star marks the source). (b) Final formation.}
    \label{fig:formation-spiral}
\end{figure}

\section{Simulation Results}
\label{sec:simulation}

We simulate three formations of planar double-integrator agents in the quadratic
map \eqref{eq:quadratic_field}. The static map has a maximum of
\(f^*=0.6\) at \(\theta^*=(4,5)^T\), with Hessian
\begin{align}
	H=\begin{bmatrix}2 & -1\\ -1 & 3\end{bmatrix}.
\end{align}
Each agent uses its own scalar field measurement and its prescribed
bias.

For the line formation in Fig.~\ref{fig:formation-line}, four
agents are assigned \(b_i=(i,i)^T\), \(i\in\{-2,-1,1,2\}\).
The targets are \((2,3)^T\), \((3,4)^T\), \((5,6)^T\), and
\((6,7)^T\). The agents start from rest at \((j/8,0)^T\),
\(j=1,\ldots,4\), respectively.

The line run uses \((\omega_x,\omega_y)=2\pi(180,300)\,\mathrm{rad/s}\),
\((k_x,k_y)=(0.45,0.675)\), and \((a_x,a_y)=(0.0495,0.04125)\).
The dither and demodulation signals are evaluated at
\(t+1/240\,\mathrm{s}\). The integration step is
\(2.5\times10^{-5}\,\mathrm{s}\) over \(150\,\mathrm{s}\).

In the eight-agent circular and logarithmic spiral formations, agent~\(i\) starts from rest at \((i/8,0)^T\).
The bias of agent~\(i\) is
\begin{equation}
	b_i=r_i
	\begin{bmatrix}
		\cos(i\pi/4)\\
		\sin(i\pi/4)
	\end{bmatrix},
	\quad i=1,\ldots,8.
	\label{eq:formation-bias}
\end{equation}
In the circular formation, every agent has \(r_i=0.5\).
For the logarithmic spiral, \(r_i=0.75^{i-1}\), so the target
radius decreases from \(1\) for agent~1 to about \(0.133\)
for agent~8.

The circular and logarithmic spiral runs use
\(\omega_x=2\pi(90)\,\mathrm{rad/s}\) and
\(\omega_y=2\pi(150)\,\mathrm{rad/s}\). In all three runs, the high-pass filter
\(s/(s+h)\) uses \(h=0.2\). The compensator parameters are
\(p_x=p_y=2\) and \(z_x=z_y=0.4\), following
Assumption~\ref{ass:compensators} for a non-diagonal Hessian.
For the circular formation, \((k_x,k_y)=(1.0,1.5)\) and
\((a_x,a_y)=(0.0225,0.01875)\). For the logarithmic spiral,
\((k_x,k_y)=(0.70,1.05)\) and \((a_x,a_y)=(0.027,0.0225)\).

In the numerical implementation, the entries of \(N(t)\eta\)
pass through a first-order low-pass filter \(0.35/(s+0.35)\)
before the bias correction is formed.

Figures~\ref{fig:formation-line}--\ref{fig:formation-spiral}
show the trajectories and final formations. In each panel~(b),
the distance from each filled dot to its target shows how
closely the agent's mean position matches its assignment.

The insets in Figs.~\ref{fig:formation-circle} and~\ref{fig:formation-spiral}
show agent~1 over three common dither periods at the same scale, with \(\Delta x\) and \(\Delta y\) measured
from its assigned target. The distance between the target
and the mean position is about \(0.0047\) for the circle
and \(0.0187\) for the spiral. 

\section{Conclusion}
We used biased extremum seeking to guide planar double-integrator
agents toward assigned positions around a source of unknown
location. Each agent relies on a local signal measurement and
its prescribed offset from the source. We use the Hessian estimate
to adjust the gradient feedback for each agent's assigned offset
from the source. In the averaged model, the input to the
compensators is zero when the agent is at its assigned position.
The compensators are designed to stabilize the motion of the
double-integrator agents. For a quadratic map, the analysis gives
conditions for a locally stable periodic response near each target.
Simulations show line, circular, and logarithmic spiral
formations. Future work will examine moving sources and
interactions between agents.

\bibliographystyle{IEEEtran}
\bibliography{dispaperRef}
\end{document}